\documentclass[a4paper,fleqn]{cas-sc}
\usepackage[authoryear]{natbib}
\usepackage{booktabs}
\usepackage{xcolor}
\usepackage{amsmath,amssymb}
\usepackage{tikz}
\usepackage{rotating}

\usetikzlibrary{positioning, arrows.meta, calc, backgrounds, fit, decorations.pathreplacing, shapes.geometric}
\definecolor{cdorange}{RGB}{235, 104, 52}
\definecolor{ciblue}{RGB}{42, 120, 214}
\definecolor{wgreen}{RGB}{46, 160, 90}
\definecolor{wfill}{RGB}{238, 238, 238}

\newcommand{\indep}{\mathrel{\perp\mkern-9mu\perp}}
\newcommand{\detdef}{$D_a$: detector trained on arm $\rho_a$ ($+$ original, $0$ neutral, $-$ reversed); $^*$frozen
front-end with input standardisation.}

\newcommand{\msd}[2]{#1\,\raisebox{-0.25ex}{\scriptsize $\pm$#2}}
\newcommand{\umsd}[2]{\underline{#1}\,\raisebox{-0.25ex}{\scriptsize $\pm$#2}}

\newcommand{\vcell}[3]{#1$_{\scriptscriptstyle\pm #2}$\,{\scriptsize(#3)}}
\newcommand{\bvcell}[3]{\textbf{#1}$_{\scriptscriptstyle\pm #2}$\,{\scriptsize(#3)}}

\begin{document}
\let\WriteBookmarks\relax

\shorttitle{Usable shortcut information in speech deepfake detection}
\shortauthors{S. Rubio et~al.}  %

\title[mode=title]{Tracing Shortcut Cues from Corpus to Decision in Speech Deepfake Detection: Usable Information and Interventions}

\author[1]{Santiago Rubio}[orcid=0009-0009-6647-3947]
\cormark[1]
\ead{s.rubio@unizar.es}
\credit{}
\affiliation[1]{organization={ViVoLab, Aragón Institute for Engineering Research (I3A), University of Zaragoza},
            city={Zaragoza},
            country={Spain}}

\author[1]{Antonio Almudévar}[orcid=0000-0002-9407-1381]
\ead{almudevar@unizar.es}
\credit{}
\affiliation[2]{organization={BTS, Business Telecommunications Services},
            country={Spain}}
\author[2]{Dayana Ribas}[orcid=0000-0003-3813-4998]
\ead{dribas@bts.io}
\credit{}
\author[1]{Antonio Miguel}[orcid=0000-0001-5803-4316]
\ead{amiguel@unizar.es}
\credit{}
\author[1]{Eduardo Lleida}[orcid=0000-0001-9137-4013]
\ead{lleida@unizar.es}
\credit{}
\author[1]{Alfonso Ortega}[orcid=0000-0002-3886-7748]
\ead{ortega@unizar.es}
\credit{}
\cortext[1]{Corresponding author}

\begin{abstract}
Speech spoofing detectors are known to exploit the non-speech around an utterance as a shortcut. Yet a detector is trained not on the stored recordings but on what the recipe delivers: common training pipelines cut, repeat and augment the audio, whereas evaluation usually uses full recordings. This data delivery step sets a cue's statistical association with the class. To know whether a detector learns the synthesis trace or a protocol artefact, the cue must be followed along this pipeline. A unified graph describes how the corpus is generated and how each phase delivers it. $\mathcal{V}$-usable information measures how much class information a family of models can extract at each stage. The study focuses on boundary non-speech, the best-documented shortcut. In training, a self-supervised detector is retrained on ASVspoof 2019 LA with its association kept, removed or reversed. At test, non-speech is inserted or removed in paired evaluation recordings, and pointwise usable information measures the shift in what the scores convey about each class.  Over five training seeds per detector, the delivered association sets the direction of the detector's dependency on the cue when adopted, while development sets sharing the training delivery fail to distinguish oppositely biased models. Because non-speech co-varies with the mechanism that produced it, passive observation alone cannot separate generative traces from artefactual cues, so generalization should also be tested under active interventions. The approach is not specific to speech: it could apply wherever a training recipe transforms data before a model receives it.

\end{abstract}



\maketitle

\section{Introduction}

Speech deepfake detectors decide whether a trial is genuine human speech (bonafide) or synthetic, produced by a speech synthesis or voice conversion system, and should do so from the trace that the producing system, its \emph{mechanism}, leaves in the signal. From compact raw-waveform models~\citep{Tak2020EndtoEndAW, tak21_asvspoof, jung22_icassp} to large self-supervised front-ends~\citep{tak22_odyssey, zhang2024xlsrsls, zhu24_asvspoof, xie24_asvspoof}, detectors reach very low error rates on the benchmarks they are developed on, yet lose much of that accuracy on another corpus, another channel or unseen synthesis systems~\citep{muller22_interspeech, liu2023asvspoof2021, mueller2024mlaad, wang2024asvspoof5}. Part of this loss comes from the unseen systems~\citep{muller24b_interspeech,liu2023asvspoof2021,wang2024asvspoof5}; another part, from nuisance factors in the acoustic channel and in how the corpus prepares its files. Channel variability is routinely handled by data augmentation~\citep{tak2021rawboost,tak22_odyssey,schafer24_asvspoof, truong24_asvspoof,ilse2021selecting, gao2023targeted}, which does not target how the files of a corpus are prepared (segmented, trimmed, normalised in level); yet in the most widely used benchmarks these properties differ systematically between bonafide and synthetic trials~\citep{delgado18_odyssey, chettri2020, muller21_asvspoof}. A detector that relies on such a property instead of the synthesis trace has learned a shortcut~\citep{Geirhos_2020}. In spoofing detection, the best-documented shortcut is non-speech: the duration of silence around the speech differs between classes in standard corpora, and detectors lose much of their accuracy when it is removed~\citep{muller21_asvspoof}.

\begin{figure}[pos=t]
  \centering
  \includegraphics[width=0.95\textwidth]{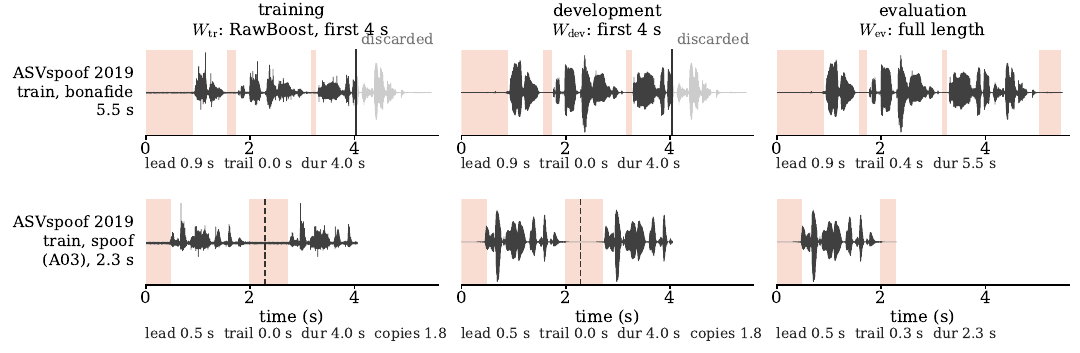}
  \caption{Overview. What training, development and evaluation deliver from two training
recordings: the first 64\,600 samples, repeated or cut (dashed: copy boundaries), versus
the whole file. Shaded: non-speech.}
  \label{fig:overview}
\end{figure}

Existing evidence for such shortcuts comes from corpus studies, which compare how a property is distributed across the two classes in the stored files~\citep{delgado18_odyssey, chettri2020, muller21_asvspoof}, and from detector studies, which add or remove non-speech in the test signal \citep{muller21_asvspoof, shim23b_interspeech} or relate black-box decisions to file properties \citep{sahidullah2025shortcut}. Both lines, and the corpus revisions they motivated \citep{wang2024asvspoof5}, examine the recording as it is stored. In practice, however, a detector never learns directly from the stored file: in each phase of the pipeline (training, development and evaluation) the standard steps that most recipes apply between the stored file and the network, here called \emph{data delivery}, transform the recording. To form fixed-length batches, most training and development recipes fit every trial into a window of a few seconds, repeating shorter recordings to fill the window, truncating longer ones, and augmenting the training audio~\citep{jung22_icassp, tak22_odyssey, tak2021rawboost}. Evaluation, in contrast, usually delivers the full-length recording. Each step can keep a cue, erase it or re-encode it into another property of the input (Figure~\ref{fig:overview}), so what the files contain, what training delivers and what evaluation probes are three different sets of cues.

This paper treats data delivery both as the place where the association of a cue with the class is set and as an instrument to diagnose it. A single graph describes how a recording is generated and how each phase delivers it, separating the trace of the mechanism from the spoken content, the channel and the preparation of the corpus files, together with the statistical association that each of them can carry with the class. Since the synthesis trace is fixed once the mechanism and the content are, an association with the class that changes while both stay fixed is, at least in part, a shortcut. The same files delivered in two different ways satisfy this condition by construction.  Retraining a detector on the same corpus files under deliveries that keep, erase, or reverse a cue's association with the class is therefore a controlled intervention on the cue rather than on the corpus; similarly, inserting or removing the cue on paired versions of the same test recordings directly tests whether the trained detector uses it.

To follow a cue along this chain, predictive $\mathcal{V}$-usable information \citep{xu2020usable} is used: the class information, in bits, that a family of predictors can extract from an input. Unlike Shannon mutual information, it can grow when a transformation makes a cue easier to read, and it places a single property, several properties jointly and a detector's score on the same scale. Its pointwise version \citep{ethayarajh2022pvi} measures, per trial and without a threshold, how much an intervention changes what the detector's score says about the class.

The contributions are as follows. First, the corpus generating process and phase-dependent data delivery are formalized in a unified graph, with usable information ($I^\pi_\mathcal{V}$) to quantify how standard recipes preserve, erase, or re-encode timing and level cues. Second, training and development deliveries are intervened on across three experimental arms ($\rho_+, \rho_0, \rho_-$)—retraining self-supervised detectors under fine-tuned and frozen front-ends—showing that, across five training seeds per detector and four benchmarks, the delivered association sets the direction of shortcut reliance when the detector adopts the cue, while adoption itself varies from seed to seed. Third, standard model selection on development sets sharing training preparation is shown to be blind to these opposing biases, and to whether a given run has adopted the cue (an empirical instance of underspecification), and that altering validation delivery unmasks this reliance. Finally, paired waveform interventions ($T$) at evaluation test whether a trained detector uses the cue, showing that, in the detectors studied, the ranking of the arms across corpora reverses with whether an evaluation set keeps the delivered association. Apart from the choice of the cue and of the way to intervene on it, the graph and the measures make no assumption specific to speech, so the approach could be transferred to other tasks in which a training recipe transforms the stored data before a model receives them.

\section{Related work}\label{sec:related}

\subsection{Shortcuts in spoofing detection}

The first shortcut cues in spoofing detection were found in the replay task, where the silence segments and the recording conditions of bonafide and replayed trials differed enough to be exploited, and the corpus was revised as a result~\citep{delgado18_odyssey, chettri2020}. In the logical-access task, trimming the silence of the ASVspoof~2019 test trials, and retraining on trimmed audio, showed how much of a detector's accuracy rested on it~\citep{muller21_asvspoof}. The hidden subsets of ASVspoof~2021~\citep{liu2023asvspoof2021} and the development and evaluation files of ASVspoof~5~\citep{wang2024asvspoof5} were later prepared to remove the best known cues. Shortcuts have also been studied by intervention: injecting an artefact, such as zeroed non-speech, into one class of the training and test data yields detectors that look perfect on the benchmark, or worse than chance when the injected class flips between training and test~\citep{shim23b_interspeech}, and mixed-effects models of the scores quantify how injected and natural factors shift a black-box detector~\citep{sahidullah2025shortcut}. These studies measure the file as stored or alter it before training. None of them follows a cue through the recipe that delivers the training windows, and none reverses an association that the corpus already carries.

Outside speech, shortcut cues are understood as spurious correlations induced by the process that generated the data, and the methods that remove them rely on some knowledge of that process, such as auxiliary labels of the nuisance or the structure of the graph~\citep{makar2022causally, puli2022outofdistribution, veitch2021counterfactual, kaur2023modeling}. The language of transportability~\citep{pearl2011transportability, bareinboim2016causal} states which parts of that process may change between domains, and it is the one adopted here. Most of these methods locate the cue in the data as stored; those that act on the input, such as targeted augmentation~\citep{ilse2021selecting, gao2023targeted}, do so during training and do not follow how evaluation delivers the cue. Which cue a model uses may also change between runs: models differing only in their seed reach the same validation score while relying on different features~\citep{damour2022underspecification}.

\subsection{Usable information and dataset difficulty} \label{sec:rel-info}

Corpus and detector studies also measure on incompatible scales: comparing how a property is distributed across the two classes does not show whether a model can exploit the difference, and a change in error rate depends on a decision threshold and mixes the two classes. Predictive $\mathcal{V}$-information \citep{xu2020usable} provides a common scale in bits. It replaces the unrestricted observer of mutual information with a family of predictors $\mathcal{V}$ and measures the reduction in their best attainable log loss. Like mutual information, it is zero for an independent variable and non-negative in the population. Unlike mutual information, it can be estimated from samples with guarantees that depend on the complexity of $\mathcal{V}$, and it can grow under a transformation of the input, since computation can make information easier for $\mathcal{V}$ to extract~\citep{xu2020usable}. It has been used to define the difficulty of a dataset for a model family, with a pointwise version for single instances, and to find annotation artefacts by measuring the usable information of transformed inputs, such as a hypothesis without its premise in natural language inference~\citep{ethayarajh2022pvi}. The use made here is the same in spirit: a descriptor of a candidate cue, alone or jointly with others, is an input transformed to keep only those cues, and its usable information about the class says how much a reader could learn from the cue alone. When the input is instead the score of a detector, a reader is a calibration map~\citep{niculescu2005predicting}, and its usable information under log loss is tied to the log-likelihood-ratio cost $C_{\mathrm{llr}}$ of speech biometrics~\citep{brummer2006application} (Section~\ref{sec:fw-pvi}).

\section{Framework}\label{sec:framework}
This section models how a corpus generates a recording (Section~\ref{sec:fw-process}) and how each phase delivers it (Section~\ref{sec:fw-delivery}), and defines the usable-information measures that trace a cue and test whether a detector uses it (Sections~\ref{sec:fw-info} and~\ref{sec:fw-pvi}).

\subsection{Generating process}\label{sec:fw-process}

Each trial is produced by a mechanism $M$: the human vocal tract, $m_0$, or a speech synthesis or voice conversion system. The class is a function of the mechanism, $Y = \mathbf{1}[M = m_0]$. What the mechanism imprints on the signal by itself is its intrinsic trace $Z$, such as the periodicity that a waveform generator leaves on any output. $Z$ is assumed to be fully defined by $M$ alone, and it is what a detector is meant to read.

\begin{figure}[pos=t]
\centering
\includegraphics{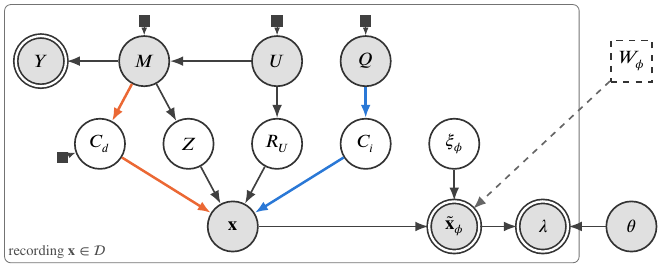}
\caption{Generating process of a recording and its delivery. Shaded: observed; white: latent; double circles: deterministic. Top row: design of the trial (mechanism $M$, content $U$, channel $Q$); middle row: latent components (trace $Z$; protocol artefact $C_d$, orange; channel artefact $C_i$, blue; content target $R_U$). Black squares: selection nodes, what may change between corpora. The detector receives $\tilde{\mathbf x}_\phi = W_\phi(\mathbf x;\xi_\phi)$, set by the phase $\phi$ (dashed), and outputs $\lambda = f_\theta(\tilde{\mathbf x}_\phi)$.}
\label{fig:process}
\end{figure}

A detector, however, learns from recordings that vary for many reasons, and the mechanism is only one of them: the design of the corpus also determines what is said and by whom, how the files are recorded and prepared, and through which channel they pass. If any of these decisions is made differently for each class, the signal carries information about the class that does not come from the mechanism. To separate the two sources of class information, the trace and everything else, the model below describes how a recording of a corpus is generated (Figure~\ref{fig:process}) and is used to define a shortcut cue and to test for one.

Everything else is set by the design of the corpus, and it reaches the signal through three further components:
\begin{itemize}
\item The \emph{content} $U$ (speaker, text, language) reaches it as its acoustic target $R_U$: the voice of the speaker and the phones of the utterance. $R_U$ fixes what is said and by whom, not how it is produced, so it is not defined by $M$. A bonafide and a synthetic trial with the same content share $R_U$.

\item The \emph{protocol} is the set of decisions made when the files are recorded and prepared: the microphone and the room for bonafide trials; segmentation, trimming or padding, level normalisation and resampling for all of them. Its acoustic consequence is the protocol artefact $C_d$: how much non-speech surrounds the speech, where the utterance starts and ends, its level and its background. $C_d$ is defined by a counterfactual, not by where it lies in the signal: the same utterance could have been recorded or prepared differently without changing the mechanism that produced it, but its trace could not.

\item The \emph{channel condition} $Q$ is any degradation applied after recording, such as a codec, a transmission or channel noise. It reaches the signal as the \emph{channel artefact} $C_i$, which differs from file to file even under the same condition.
\end{itemize}

The recording combines the four components, $\mathbf x=g(Z,R_U,C_d,C_i)$. The map $g$ need not be additive: the same trace may show differently on different content, as when a vocoder fails differently on high and low voices. Mechanism and content meet inside $g$, not in a component of their own.

The design decisions on content and protocol are not independent of the mechanism. The corpus chooses which content each mechanism receives, which is represented by the edge $U\rightarrow M$ and its conditional $P(M\mid U)$. In one corpus the synthetic trials imitate the bonafide speakers, in another a separate set of speakers, and a multilingual corpus may have languages that only synthesis systems speak. The edge states which mechanism produces a trial, not how the mechanism works. The protocol, in turn, depends on the mechanism: bonafide and synthetic recordings often go through different pipelines, and a synthesis pipeline may insert silence or set the output level on its own. In the corpora used here, the channel is assigned alike to both classes, so $Q$ has no parent. Two kinds of path thus link $Y$ to $\mathbf x$ without passing through the trace:

\begin{itemize}
\item through the protocol, $Y\leftarrow M\rightarrow C_d\rightarrow\mathbf x$;
\item through the content, $Y\leftarrow M\leftarrow U\rightarrow R_U\rightarrow\mathbf x$.
\end{itemize}

What sets these paths apart from the trace is what fixes the association they carry. Along $Z$, it is fixed by the mechanism: $P(Z \mid M)$ and $g$ are the same in every corpus. Along the other paths, it is fixed by the design of the corpus, since each corpus has its own population of content $P(U)$, its own assignment $P(M \mid U)$ and its own preparation $P(C_d \mid M)$. In the terms of transportability \citep{pearl2011transportability}, the selection nodes lie on $M$, $U$, $Q$ and $C_d$. In another corpus, the association these paths carry may therefore be weaker, absent or reversed. $C_d$ is the only latent component whose own conditional changes between corpora, since a codec degrades a file in the same way in every corpus but each corpus prepares its files differently; hence the subscripts, $d$ for the component that depends on the corpus and $i$ for the one that does not. A shortcut cue is any property of $\mathbf x$ whose association with $Y$ travels, at least in part, along a path other than $M \rightarrow Z \rightarrow \mathbf x$ \citep{Geirhos_2020}. A property of the trace that depends on the content is not a shortcut cue, although it transfers only to corpora where the mechanisms receive similar content.

Neither $Z$ nor $C_d$ is observed, so $C_d$ is approximated with descriptors
$c(\mathbf x)$ of candidate shortcut cues measured on the recording (Section~\ref{sec:setup-desc}). A descriptor, however, does not isolate $C_d$: it is computed from the whole recording and may also reflect the trace. The non-speech around a synthetic utterance reflects where its file was cut, but its noise floor may reflect the vocoder. A descriptor alone therefore cannot tell whether its association with the class is a shortcut. What can tell is whether that association changes when it should not: the trace depends only on the mechanism, so its association with the class stays the same wherever the same mechanisms produce the same content. Hence the criterion: under label-agnostic transformations that leave the expression of the trace unchanged, a property whose association with $Y$ changes while neither the mechanisms, nor their shares within each class, nor the content change is, at least in part, a shortcut cue. What the criterion can show depends on how controlled the comparison is (Section~\ref{sec:corpora}):

\begin{itemize}
  \item strong, for the same recordings under two different transformations, which share every mechanism and every content by construction; each stored recording is called the source recording of its transformed versions;
  \item medium, when the same mechanisms receive other content, as in two partitions of a corpus with the same systems and different speakers, where it holds only for properties that the content does not move;
  \item weak, across corpora with different systems, where mechanisms and content may both differ.
\end{itemize}
The converse does not hold: an association that persists may come from a protocol that two corpora share. An intervention on the property in the waveform is needed to separate the two kinds of path (Section~\ref{sec:fw-pvi}). The strongest comparison is thus not between corpora but within one: the same files handed to the detector in two different ways. This is what training recipes do, as the next section shows.

\subsection{Delivery}\label{sec:fw-delivery}

A detector pipeline consists of three phases: training fits its parameters, the development (dev) set is used for model selection, and evaluation scores the test trials. Phase $\phi\in\{\mathrm{tr},\mathrm{dev},\mathrm{ev}\}$ hands the detector the delivered signal
\begin{equation}
  \tilde{\mathbf{x}}_\phi = W_\phi(\mathbf{x};\xi_\phi),
  \label{eq:delivery}
\end{equation}
where $W_\phi$ is the delivery operator of the phase and $\xi_\phi$ represents its random draws (window position, augmentation), independent of $(\mathbf{x},Y)$. In Figure~\ref{fig:process}, the phase acts as a regime indicator: it alters the signal reaching the detector without changing the underlying generating process of the recording.

The delivered cues $\tilde{\mathbf{c}}_\phi = c(\tilde{\mathbf{x}}_\phi)$ need not match those of the stored file. Delivery can \emph{keep} a cue, \emph{erase} it, or \emph{re-encode} it into another feature of the input (Figure \ref{fig:overview}). The three phases need not agree either: a cue kept in training but erased at evaluation is learned in one distribution and tested in another.

Because standard delivery operators $W_\phi$ (including data augmentation) are label-agnostic, the file and the delivered input form a Markov chain $Y \to \mathbf{x} \to \tilde{\mathbf{x}}_\phi$. By the data-processing inequality~\citep[Thm.~2.8.1]{cover2006elements}, $I(\tilde{\mathbf{x}}_\phi; Y) \le I(\mathbf{x}; Y)$; any total Shannon information lost via truncation or erasure is irreversible. However, this bound governs the full waveform $\mathbf{x}$, not an individual acoustic descriptor. A specific delivered descriptor $\tilde{\mathbf{c}}_\phi$ can carry more class information than its file-level counterpart $c(\mathbf{x})$ because delivery can re-encode information across properties, such as repeating a short recording, which converts its duration into a number of repetitions and its trailing silence into internal pauses. Furthermore, re-encoding can increase the practical accessibility of that information for a capacity-constrained model (Section~\ref{sec:fw-info}).

\vspace{-6pt}
\paragraph{Interventions on the delivery.}
While standard data augmentation applies label-agnostic perturbations to simulate channel invariants, testing whether a detector actively relies on a protocol shortcut requires intervening directly on the cue--class association. This is implemented by preceding the standard delivery $W_\phi$ with an intervention operator $\rho_a$ across three experimental arms $a \in \{+, 0, -\}$:
\begin{equation}
  \tilde{\mathbf{x}}^{a}_\phi
  = W_\phi\big(\rho_a(\mathbf{x}, Y; \xi_\rho);\,\xi_\phi\big),
  \qquad \phi\in\{\mathrm{tr},\mathrm{dev}\},
  \label{eq:arm}
\end{equation}
where $\xi_\rho \indep (\mathbf{x}, Y)$ denotes the random draws of the intervention.
\begin{itemize}
  \item The \emph{original arm} ($a = +$) is the identity mapping, $\rho_+(\mathbf{x}, Y; \xi_\rho) = \mathbf{x}$, leaving the standard delivery unchanged.
  \item The \emph{neutral arm} ($a = 0$) is a label-agnostic operator, $\rho_0(\mathbf{x}; \xi_\rho)$, that truncates the leading and trailing non-speech of every recording to a short random margin determined by $\xi_\rho$. Because it does not read $Y$, it stays within the Markov chain $Y \to \mathbf{x} \to \tilde{\mathbf{x}}^0_\phi$ while reducing the statistical association between boundary silence and the class to that of a margin drawn independently of it.
  \item The \emph{reversed arm} ($a = -$) is a label-conditional operator, $\rho_-(\mathbf{x}, Y; \xi_\rho)$, that applies this truncation exclusively to bonafide recordings ($Y = 1$) while leaving synthetic recordings ($Y = 0$) intact. By conditioning directly on $Y$, it breaks the Markov chain and injects an inverted association between leading non-speech and the class.
\end{itemize}
In all three arms, the stored corpus and the evaluation delivery $W_{\mathrm{ev}}$ remain strictly unmodified. Applying $\rho_a$ to $\mathrm{dev}$ as well as $\mathrm{tr}$ ensures that model selection evaluates each detector under the same delivery as its training.

\subsection{Usable Information about Cues}\label{sec:fw-info}

Mutual information is invariant to any invertible re-encoding of a cue and
blind to whether a reader of limited capacity, trained on finite data, can
extract it. The framework therefore uses usable information~\citep{xu2020usable}, which
makes information relative to a family $\mathcal{V}$ of predictors called
readers. A reader $q\in\mathcal{V}$ maps an input $x$ to a predictive distribution $q(y\mid x)$ over the class. Given a reference prior $\pi$, the predictive conditional entropy of $Y$ given $X$ is the minimum class-weighted log loss achievable within $\mathcal{V}$:
\begin{equation}
  H^{\pi}_{\mathcal{V}}(Y\mid X)=\inf_{q\in\mathcal{V}}\sum_{y}\pi(y)\,
  \mathbb{E}_{X\mid Y=y}\big[-\log_2 q(y\mid X)\big],
  \label{eq:hv}
\end{equation}
and the usable information is the reduction it brings over predicting $\pi$
for every trial,
\begin{equation}
  I^{\pi}_{\mathcal{V}}(X\to Y)=H(\pi)-H^{\pi}_{\mathcal{V}}(Y\mid X).
  \label{eq:iv}
\end{equation}
It evaluates to zero when $X$ is independent of $Y$ and, unlike Shannon mutual information, can grow when a transformation renders a cue more decodable for $\mathcal{V}$~\citep{xu2020usable}.

\vspace{-6pt}
\paragraph{Reference prior.}
The detectors are trained with a cross-entropy weighted to balance the classes,
that is, at equal priors, and all information is measured in the same regime,
$\pi=(1/2,1/2)$. Then $H(\pi)=1$~bit, so usable information is both a
number of bits and a fraction of the class entropy. Each class weighs half
whatever its share in a set, so values are comparable across corpora whose
bonafide share ranges from 10 to 20\,\%. The same prior is used in every phase and corpus. With $\pi$ fixed,
Eq.~\eqref{eq:hv} depends only on the class-conditional distributions, which
delivery and corpora change, and not on the share of each class, which each
corpus sets by design.

\vspace{-6pt}
\paragraph{Offered and delivered cues.} Evaluating Eq.~\eqref{eq:iv} across the pipeline quantifies shortcut flow. The corpus \emph{offers} $I^{\pi}_{\mathcal{V}}(c(\mathbf{x})\to Y)$ in its stored files. Phase $\phi$ \emph{delivers} $\mathbb{E}_{\xi_\phi}\big[I^{\pi}_{\mathcal{V}}(\tilde{\mathbf{c}}_\phi\to Y)\big]$, averaged over delivery draws. A cue is \emph{erased} if it is offered by the corpus but yields zero usable information upon delivery; it is \emph{re-encoded} if a delivered descriptor conveys more information than its raw counterpart, either due to information transferred from other properties or a representation more accessible to $\mathcal{V}$. 

Usable information has no sign; the direction of a single descriptor is $s_\phi=\mathrm{sign}(\mathrm{AUC}_\phi-1/2)$, where $\mathrm{AUC}_\phi$ is the probability that a bonafide trial of phase $\phi$ has a larger value than a synthetic one, and signed values $s_\phi I^{\pi}_{\mathcal V}$ are reported, positive when the descriptor is larger in bonafide trials. The direction also decides what model selection can see. When the dev set mirrors the training preparation and delivery, all delivered cues preserve their training polarity. Consequently, standard validation performance cannot distinguish a detector that relies on shortcut artefacts from one that genuinely detects the intrinsic trace $Z$, nor a run that adopted the cue from one that did not. This is a concrete instance of underspecification~\citep{damour2022underspecification}: competing models achieve equivalent in-distribution validation performance despite learning different decision rules. Even if dev is prepared under an alternative protocol, passive observation of a performance drop cannot disentangle whether the shortcut failed due to an unseen synthesis mechanism or an altered preparation protocol.

\begin{figure}[pos=t]
    \centering
    \includegraphics[width=\linewidth]{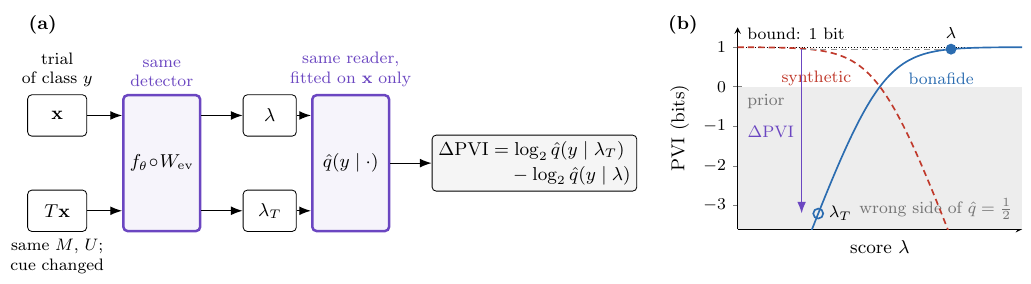}
    \caption{Paired change of pointwise usable information. (a) A trial and its intervened version $T\mathbf x$, scored by the same detector and read by the same reader $\hat q$. (b) PVI versus score at equal priors (illustrative): a trial gains at most 1 bit, and one that loses more than 1 bit crosses $\hat q = 1/2$.}
    \label{fig:dpvi}
\end{figure}
\vspace{-6pt}
\paragraph{Readers and estimation.}
For acoustic descriptors, $\mathcal{V}$ is a generalized additive logistic model without pairwise feature interactions: the log-odds of the class is the sum of smooth non-linear univariate functions. This structure prevents the reader from exploiting spurious cross-feature dependencies, while capturing non-redundant joint information when multiple descriptors are evaluated together. All quantities are estimated out of fold across five folds with weights $\pi(y)/\hat{\pi}(y)$.

\subsection{Pointwise Information and Interventions}\label{sec:fw-pvi}

Usable information averages over trials; its pointwise
version~\citep{ethayarajh2022pvi} assigns it to each one. With $q^*$
the reader that attains Eq.~\eqref{eq:hv},
\begin{equation}
  \mathrm{PVI}(x\to y)=\log_2 q^*(y\mid x)-\log_2\pi(y)
  =\log_2 q^*(y\mid x)+1
  \label{eq:pvi}
\end{equation}
is the number of bits by which the input raises the probability of the true
class above the prior. Its class-weighted mean is
$I^{\pi}_{\mathcal{V}}(X\to Y)$. At equal priors a trial gains at most one bit,
and its PVI is positive exactly when the reader places it on the correct side
of $q=1/2$. A bonafide trial given $q=0.9$ carries $0.85$ bits, and one
given $q=0.3$ carries $-0.74$. Losses are unbounded, so a trial at the bound
that loses more than one bit changes its decision.

\vspace{-6pt}
\paragraph{Score of a detector.}
At evaluation, a detector reduces each delivered trial to a score $\lambda=f_\theta(\tilde{\mathbf{x}}_{\mathrm{ev}})$ on a log-odds scale. Its reader is an affine calibration, $q(\mathrm{bonafide}\mid\lambda)=\sigma(\alpha\lambda+\beta)$ with $\alpha\ge0$: the reader may rescale and shift the score but not reverse it, so that it calibrates the direction the detector asserts instead of correcting it from the evaluation labels. Since the family contains the flat reader ($\alpha=0$), which ignores the score~\citep{xu2020usable}, the maximum-likelihood fit gives $\alpha=0$ whenever an unconstrained fit would give a negative slope: a score that points to the wrong class carries no usable information for this family, even if it still ranks some trials correctly. The usable information of the score is then $1-C_{\mathrm{llr}}$ after calibration, which is bounded by $1-C_{\mathrm{llr}}^{\min}$~\citep{brummer2006application}.
A detector score and a protocol cue may share information about the class without the score functionally depending on the cue: a detector that reads exclusively the intrinsic trace $Z$ still correlates with any protocol cue that co-varies with $Z$ across the corpus. Whether a detector actively uses a cue is therefore tested, as in Section~\ref{sec:fw-process}, by changing the cue while holding the generative mechanism and content fixed.

\vspace{-6pt}
\paragraph{Interventions on the evaluation signal.}
In structural causal models, an ideal intervention $\mathrm{do}(C_d=c)$ sets a latent variable while leaving all other mechanisms untouched. In speech, however, latent components cannot be manipulated in isolation; only the observable waveform can be altered. An empirical intervention operator $T$ is therefore defined that emulates $\mathrm{do}(C_d=c)$ by modifying the target cue in the signal (e.g., trimming or inserting boundary non-speech), mapping a source recording $\mathbf{x}$ to $T\mathbf{x}$. $T$ is assumed to leave the intrinsic trace $Z$, acoustic content $R_U$, and channel $C_i$ invariant, acting functionally on $C_d$ alone. Its effect on the detector is measured by the paired shift:
\begin{equation}
  \Delta\mathrm{PVI}_{\mathbf{x}}(T)
  =\log_2\hat q(y\mid\lambda_T)-\log_2\hat q(y\mid\lambda),
  \label{eq:dpvi}
\end{equation}

where $\lambda$ and $\lambda_T$ are the scores of $\mathbf{x}$ and
$T\mathbf{x}$, and $\hat q$ is a single reader fitted on the untransformed
scores, out of fold over source recordings (Figure~\ref{fig:dpvi}).

Importantly, $\Delta\mathrm{PVI}$ does not quantify the usable information of the intervened dataset itself—which a refitted reader could partly recover by moving its threshold and rescaling its slope—but rather the paired change in what the frozen reader concludes about each trial. It provides the continuous, information-theoretic counterpart of tracking thresholded decision flips. Averaged over both classes at equal priors, the mean paired change equals the negative shift in log-likelihood ratio cost ($-\Delta C_{\mathrm{llr}}$) under frozen calibration. PVI is kept rather than the averaged cost because it places descriptors, delivered inputs and scores on one scale, and because its pointwise form gives the change and the decision of each trial. Since it is read through the affine reader, the size of $\Delta$PVI also scales with the slope $\alpha$, so comparisons across detectors are read together with the share of flipped trials. Because unbounded negative losses dominate empirical means when overconfident models fail, the mean $\Delta\mathrm{PVI}$ is complemented with the proportion of \emph{decision flips}, trials whose PVI changes sign.

\begin{figure}[pos=t]
\centering
\includegraphics[width=\textwidth]{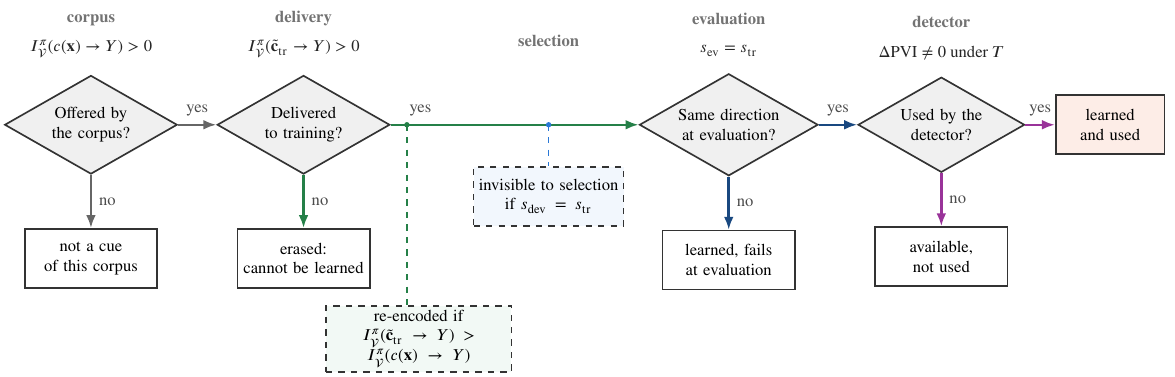}
\caption{The diagnostic chain for one descriptor, from what the corpus offers to what the detector uses; ``no'': the cue stops. Arrow colour: deciding quantity, offered (grey), delivered (green), direction at evaluation (blue; $s_\phi$: sign in phase $\phi$) and paired $\Delta$PVI (violet). Dashed: side tests that do not stop the chain.}
\label{fig:flow}
\end{figure}
\vspace{-6pt}
\paragraph{Arms as controls.}
Let $D_a$ be a detector trained under arm $\rho_a$. Because an empirical waveform intervention $T$ may have side-effects beyond an ideal latent intervention, the arms turn the test into a contrast. An intervention that acts genuinely through the targeted cue moves the scores and PVI of $D_+$ and $D_-$ in opposite directions (in the direction of the rule each run adopted) while leaving the neutral detector $D_0$ in place. A response in $D_0$ shows that $T$ acts through another route: another property, an artefact of $T$, or cue values unseen in training. Opposite responses in $D_+$ and $D_-$ show reliance on what the arms change jointly, not on leading non-speech alone. These opposite responses need not match in magnitude, since information gains are bounded by 1\,bit while losses are unbounded. Figure~\ref{fig:flow} summarizes this sequence of diagnostic tests, from what the corpus offers to what the detector uses.

\section{Experimental setup}\label{sec:setup}

This section instantiates the proposed framework into an empirical pipeline to evaluate detectors trained on ASVspoof~2019 LA across four diverse benchmarks. It first maps these corpora onto the components of the generating process (Section~\ref{sec:corpora}), then defines the acoustic descriptors and readers used to estimate usable information (Section~\ref{sec:setup-desc}), and outlines the detector architectures, delivery arms, and evaluation interventions (Section~\ref{sec:recipe}).

\subsection{Corpora and Cross-Benchmark Comparisons}\label{sec:corpora}

\begin{figure}[pos=t]
\centering
\includegraphics[width=\textwidth]{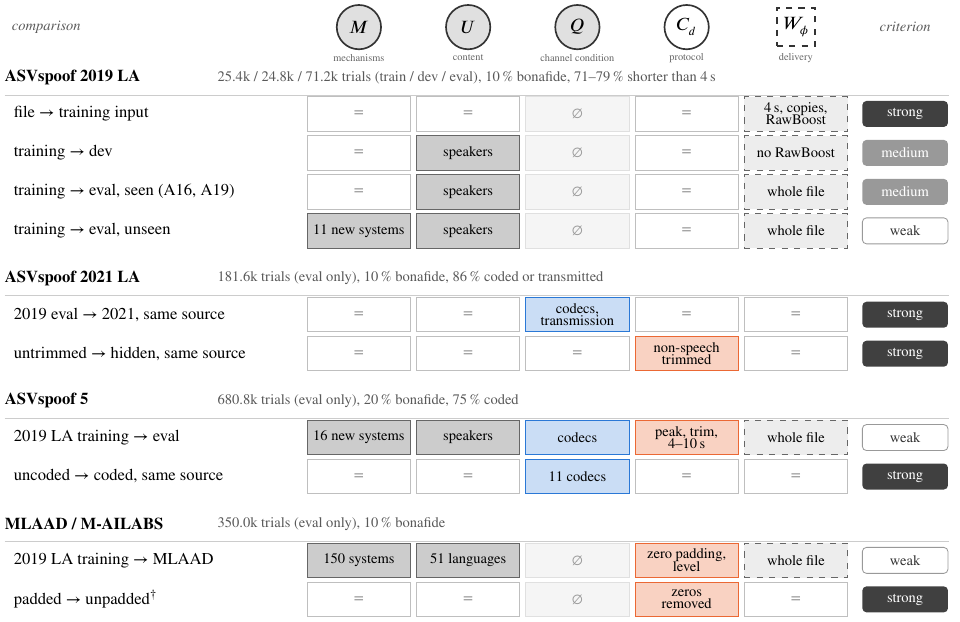}
\caption{Corpora and comparisons. Each row compares two sets of recordings over the nodes of the generating process (Figure~\ref{fig:process}) and the delivery $W_\phi$: coloured, differs; $=$, shared; $\varnothing$, absent from both; last column, strength of the criterion (Section~\ref{sec:fw-process}). Per corpus: trials, share of bonafide trials and, for ASVspoof 2019 LA, share of files shorter than the training window. $^\dagger$Constructed for this study.}
\label{fig:corpus-map}
\end{figure}

All recordings are standardised to 16\,kHz, 16-bit single-channel audio. While sharing this digital format, the corpora differ substantially in their acoustic environments, utterance durations, and file preparation. Figure~\ref{fig:corpus-map} maps these benchmarks and the experimental comparisons onto the causal components of the generating process (Figure~\ref{fig:process}).

\vspace{-6pt}
\paragraph{ASVspoof 2019 LA}~\citep{ASVspoof19,wang2020asvspoof2019} serves as the training and development corpus. Its bonafide trials are drawn from the VCTK corpus~\citep{vctk2019}, and every training speaker is targeted by the synthetic attacks. Training and development share the synthesis systems (A01--A06) and the preparation of the files and differ only in their speakers, so a cue whose association with the class holds in training also holds in dev. The evaluation partition adds eleven unseen systems and two seen ones (A16 and A19, identical to A04 and A06). 

\vspace{-6pt}
\paragraph{ASVspoof 2021 LA}~\citep{liu2023asvspoof2021} preserves the mechanisms and speakers of the 2019 evaluation set while transmitting most trials through telephony networks and lossy audio codecs, representing an isolated shift in the channel condition $Q$. Additionally, its \emph{hidden} subset removes edge non-speech from every recording, providing a controlled shift in the protocol artefact $C_d$. Every coded, transmitted, or hidden file is a transformed version of a source recording that also appears untransformed, enabling strictly paired comparisons.

\vspace{-6pt}
\paragraph{ASVspoof 5}~\citep{wang2024asvspoof5} derives its bonafide trials from Multilingual LibriSpeech~\citep{pratap2020mls}. It shares no synthesis systems with the training corpus and introduces adversarial attacks~\citep{panariello23_malafide,todisco24_malacopula} as well as diverse codec conditions. Its evaluation audio was curated to actively discourage shortcut learning: signals are peak-normalised, boundary silence is partially trimmed, and durations are constrained between 4 and 10\,s. Comparing ASVspoof~5 against the training set constitutes a \emph{weak} cross-corpus shift where mechanisms, content, and preparation vary simultaneously; however, its uncoded and coded trials provide paired channel contrasts.

\vspace{-6pt}
\paragraph{MLAAD v8}~\citep{mueller2024mlaad} gathers synthetic speech from 150 text-to-speech systems in 51 languages. Its bonafide speech comes from M-AILABS audiobooks \citep{solak2019mailabs} in 8 languages, sampled evenly across books to 10\,\% of the size of MLAAD, so content and mechanism are strongly dependent ($U \to M$). Crucially, every bonafide file begins and ends with exactly 0.5\,s of digital zeros absent from all synthetic recordings, a protocol artefact that perfectly separates the classes in the raw distribution. Trimming these zero runs from bonafide files, or prepending them to synthetic files, yields a controlled intervention on $C_d$ constructed for this study.

\subsection{Acoustic Descriptors and Readers}\label{sec:setup-desc}

$C_d$ is approximated with descriptors computed from the speech boundaries found by the Silero voice activity detector \citep{Silero_VAD} (32-ms frames, speech threshold 0.5, default smoothing). They fall into two groups:
\begin{itemize}
  \item \emph{timing}: leading, trailing and internal non-speech durations, total non-speech fraction, number of speech segments, total duration, and runs of exact digital zeros at the boundaries;
  \item \emph{level}, over 20-ms windows: peak level (dBFS), non-speech level relative to the peak, speech-to-non-speech ratio, and active speech level (mean power of the frames within 30\,dB of the peak).
\end{itemize}
Descriptors are measured both on stored files, $c(\mathbf x)$, and on delivered signals, $\tilde{\mathbf c}_\phi = c(\tilde{\mathbf x}_\phi)$, averaging stochastic deliveries over two independent draws. Since training and dev deliver every trial as a window of $N_w$ samples, the delivered duration is constant; for these deliveries it is replaced by the number of copies that fill the window, $N_w/|\mathbf x|$ for recordings shorter than $N_w$ samples after the trimming of the arm and 1 otherwise, with its sign reversed so that it reads like the duration it stands for (more copies, shorter recording). Durations and copy counts are log-transformed as $\log(1+\cdot)$; undefined values, such as the non-speech level of a recording without non-speech, are omitted, and descriptors constant within a set are dropped.

To read these descriptors, the reader family of Section~\ref{sec:fw-info} is implemented as an additive logistic regression: each continuous descriptor is expanded in cubic B-splines with knots at the 0, 20, \dots, 100\,\% quantiles and constant extrapolation beyond the tails, and point masses held by at least 10\,\% of the training trials (such as zero leading non-speech) receive their own indicator. The expansions are fitted by L-BFGS with an $\ell_2$ penalty ($C = 10$), and predicted probabilities are clipped at $10^{-12}$. Out-of-fold estimates use five class-stratified folds with weights $\pi(y)/\hat\pi(y)$.

Detector scores need a different reader. Interventions can push scores beyond the range seen during fitting, where non-parametric calibrators saturate: spline and isotonic readers impose a probability floor of $10^{-4}$ or clip extreme trials to 0 and 1, producing PVI penalties as large as $-38.9$ bits. Scores are therefore read with the affine calibration of Section~\ref{sec:fw-pvi}, $\hat q(\text{bonafide} \mid \lambda) = \sigma(\alpha\lambda+\beta)$ with $\alpha\ge0$ \citep{Platt1999}, whose constant log-odds slope extrapolates stably; its estimates vary by at most 0.002 bits (standard deviation) across fold splits. It is fitted with balanced class weights on the unperturbed trials of each benchmark, in five folds grouped by source recording, so that no transformed version of an utterance leaks across folds. When the untransformed scores of a seed point to the wrong class on a benchmark, that is, when an unconstrained fit would give a negative slope, its fitted reader is flat ($\alpha=0$): the seed adds zero to every cell of that benchmark, and its response shows only in error rates.

\subsection{Detectors, Delivery Arms, and Evaluation Interventions}\label{sec:recipe}

\paragraph{Architecture and training regimes.}
All detectors follow a self-supervised pipeline~\citep{tak22_odyssey}: an XLS-R-300M front-end~\citep{babu22_interspeech} via a 128-dimensional projection to an AASIST graph neural network~\citep{jung22_icassp}, which outputs the score $\lambda$. They are trained with class-weighted cross-entropy and Adam for 25 epochs, in batches of 24 windows of $N_w = 64\,600$ samples with RawBoost augmentation redrawn at every epoch~\citep{tak2021rawboost}, and the epoch with the lowest dev loss is selected ($\hat e$). Two front-end regimes are trained: \emph{fine-tuned}, with front-end and back-end trained jointly (learning rates $10^{-6}$ and $10^{-5}$), and \emph{frozen}, denoted $D_a^*$, with fixed XLS-R weights (back-end rate $10^{-5}$) and the waveform standardised (Std) to zero mean and unit variance in every phase, as in pre-training. Full unwindowed audio is delivered at evaluation. Each detector is trained with five random seeds, which set the initialisation of the newly trained layers, the order of the batches and the random draws of the training delivery; the dev delivery is the same for every seed. The epoch $\hat e$ is selected separately for each seed, and results are reported as mean and standard deviation over the five seeds, or seed by seed where the seeds disagree.

\vspace{-6pt}
\paragraph{Implementation of delivery arms.}
The training and dev delivery arms $\rho_a$ ($a \in \{+, 0, -\}$, Eq.~\eqref{eq:arm}) are implemented via boundary trimming, preserving 30\,ms of edge non-speech plus a random margin from $\mathcal{U}(0, 0.1\,\mathrm{s})$ without splicing. The clean contrast isolating boundary non-speech is between $\rho_0$ and $\rho_-$. Trimming leading silence in $\rho_-$ lets more trailing speech into the fixed 4-s window, also moving trailing duration and non-speech fraction.

\vspace{-6pt}
\paragraph{Evaluation interventions and analysis metrics.}
To test functional reliance on shortcut cues, controlled waveform interventions $T$ are applied prior to evaluation delivery (Figure~\ref{fig:corpus-map}). Protocol interventions ($T_{C_d}$) perturb boundary silence: \emph{Z50} prepends digital zeros equal to half the file duration (evaluated on 2019 LA, untrimmed 2021 LA, and ASVspoof~5). In a frozen detector, standardisation turns such a block of zeros into a change of level as well: the zeros lower the variance of the file by a factor of 1.5, so standardisation scales the speech up by a factor of $\sqrt{1.5}$. Frozen detectors therefore receive \emph{N50} instead, which prepends white Gaussian noise of the same duration and of the mean power of the recording, so that standardisation leaves the level of the speech unchanged. The two interventions are compared only within a regime, fine-tuned against fine-tuned and frozen against frozen, never across the two; \emph{H} evaluates the silence-trimmed hidden subset of 2021 LA, while \emph{Z50 on H} (N50 on H for frozen detectors) restores leading non-speech to it; and \emph{pad$\pm$} strips the 0.5-s zero runs from bonafide files ($\text{pad}-$) or prepends them to synthetic files ($\text{pad}+$) in MLAAD. Conversely, channel interventions ($T_Q$) exploit the paired transmissions and lossy codec conditions provided natively by the challenge organizers in ASVspoof~2021 LA and ASVspoof~5 (narrowband, G.722 wideband, and PSTN telephony lines), which serve as natural controls not designed to target boundary non-speech.

Decisions are evaluated at $\lambda=0$ and at the unperturbed EER threshold of each seed, quoting False Rejection Rate (FRR) on bonafide trials and False Acceptance Rate (FAR) on synthetic trials. Paired shifts $\Delta\mathrm{PVI}$ (Eq.~\eqref{eq:dpvi}) are computed seed by seed, with $\hat q$ fitted on the untransformed scores of the same seed, and reported by their mean and share of decision flips, as mean $\pm$ standard deviation over the five seeds. This spread covers the variation between training runs, not the sampling of trials; with five seeds it is descriptive, so differences between detectors are interpreted only when they exceed it. When the untransformed scores of a class carry less than 0.1\,bit (mean over seeds), $\Delta$PVI is ill-conditioned; such cells are marked non-informative (n.i.) and reported by their EER before and after the intervention. Under an intervention $T$, the drop in information under frozen calibration decomposes into:
\begin{equation}
I_{\mathrm{clean}}-I_{\hat{q}}=\big(I_{\mathrm{clean}}-I_{\mathrm{refit}}\big)+\big(I_{\mathrm{refit}}-I_{\hat{q}}\big),
\label{eq:info-calib}
\end{equation}
where $I_{\mathrm{clean}}$ is the usable information of the untransformed scores under $\hat q$, $I_{\hat q}$ the information that the transformed scores give under the same $\hat q$, which turns negative when the reader is misled and is then a cross-entropy gain rather than usable information, and $I_{\mathrm{refit}}$ that of the transformed scores under a reader refitted on them out of fold. It is the affine-reader counterpart of the split of $C_{\mathrm{llr}}$ into $C_{\mathrm{llr}}^{\min}$ and calibration loss~\citep{brummer2006application}: the first term is lost to any affine recalibration, the second is recoverable by one. Concurrent interventions are compared against the sum of single effects on the class log-odds scale, $m=(2y-1)(\alpha\lambda+\beta)/\ln 2$, to test for additivity.

\section{Results}\label{sec:results}

The six detectors are followed along the chain of Figure~\ref{fig:flow}, one test per subsection: what the files offer and each arm delivers (Section~\ref{sec:res-delivered}), what model selection sees (Section~\ref{sec:res-dev}), whether the direction of the cue holds at evaluation (Section~\ref{sec:res-eval}) and whether the detector uses it (Section~\ref{sec:res-detector}). 
\subsection{Offered and delivered cues}\label{sec:res-delivered}

\begin{figure}[pos=!t]
\centering
\includegraphics[width=\textwidth]{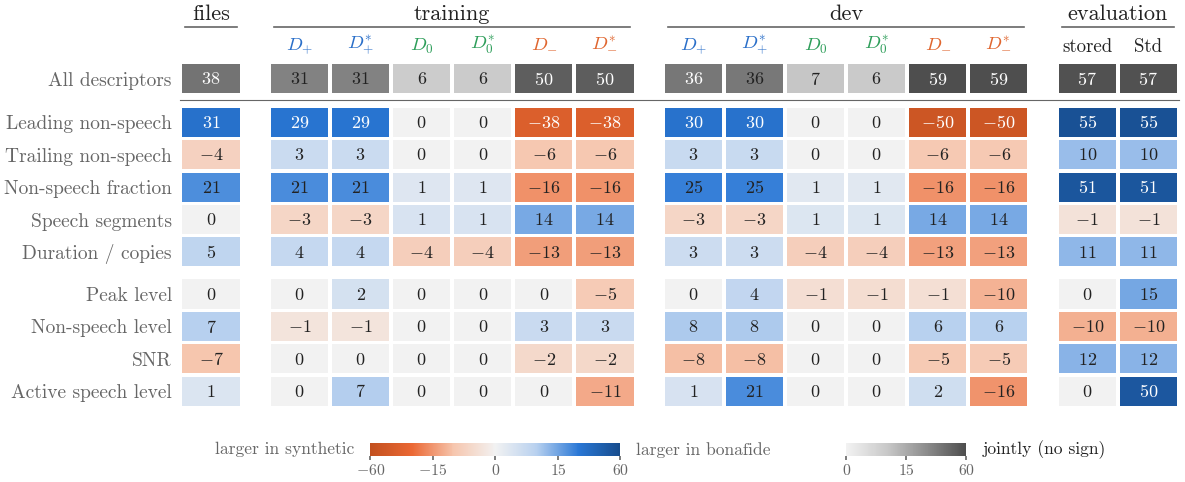}
\caption{Usable information ($I^{\pi}_{\mathcal V}$, \% of $H(Y)=1$\,bit) of the descriptors in ASVspoof 2019 LA deliveries, equal priors. Top row: all descriptors jointly (unsigned); other rows signed by $s_\phi$ (blue: larger in bonafide; orange: larger in synthetic). Training and dev: mean of two draws; evaluation: stored (fine-tuned) and standardised (Std, frozen). \detdef}
\label{fig:delivery-matrix}
\end{figure}

This subsection measures what the training files offer and what each arm actually hands to the detector. In short, the files offer the same cue to every arm, but each arm delivers a different one. The training files of ASVspoof 2019 LA carry usable information about the class in all descriptors jointly (38\,\% of $H(Y)$), mostly through the leading non-speech and the non-speech fraction, both larger in bonafide trials (Figure~\ref{fig:delivery-matrix}). The delivered descriptors $\tilde{\mathbf c}_{\mathrm{tr}}$ show that the original arm delivers the leading non-speech with its direction, the neutral arm erases it, and the reversed arm reverses it more sharply than the files held it: trimming the bonafide edges leaves almost no bonafide trial with leading non-speech, while synthetic trials keep theirs.

Erasing the cue at the edges does not erase it from the input, because the training window re-encodes it. Shorter recordings are repeated to fill the window, and trimming shortens most the files with the longest edges, which then need more copies. In the reversed arm, bonafide trials become the shorter ones: the duration delivered as copies separates the classes on its own, although the files carry duration only weakly, and the copy boundaries make bonafide trials the ones with more speech segments. The same mechanism keeps the neutral arm from delivering a null input: duration delivered as copies still carries a small share of the class information, and trimming leaves small imbalances that depend on the mechanism.

Input standardisation adds a second copy of the cue as loudness: dividing by the root-mean-square value raises the speech of a recording with a non-speech fraction $f$ by about $-10\log_{10}(1-f)$\,dB. The active speech level, absent from the stored files, carries much of the class information in the standardised evaluation delivery and follows the arm in training. Dev inherits the association of each arm, slightly stronger than training (Figure~\ref{fig:delivery-matrix}).

The original arm thus delivers the cue with its direction, the neutral arm almost erases it, and the reversed arm inverts it and re-encodes it in copies, in both regimes, with an additional level copy for the frozen detectors. Since dev inherits these associations, the next question is whether model selection can tell the arms apart.

\subsection{What model selection sees}\label{sec:res-dev}

\begin{figure}[pos=!t]
\centering
\includegraphics[width=0.78\textwidth]{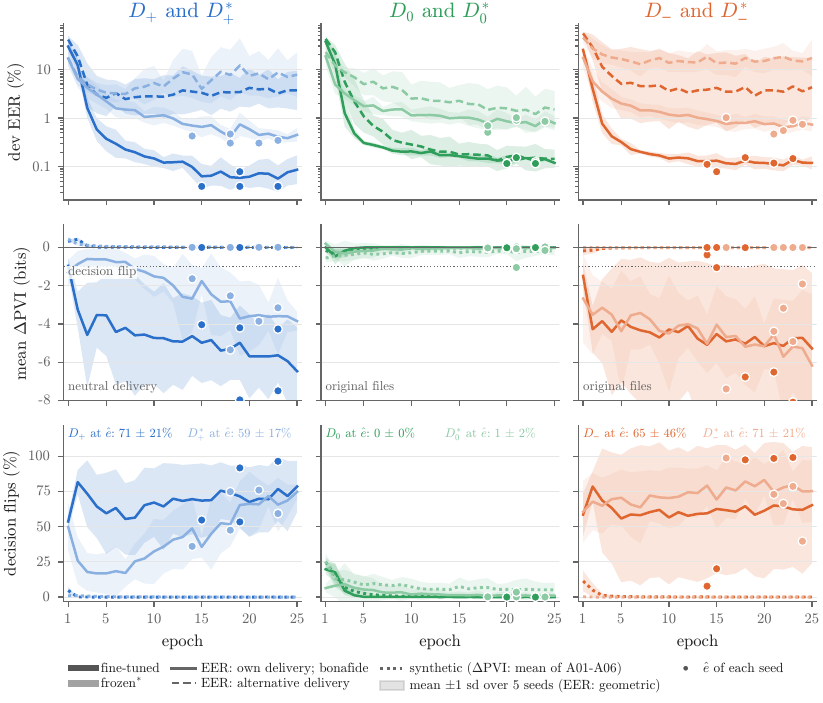}
\caption{Model selection on ASVspoof 2019 LA across epochs, under the native delivery and an alternative one that alters edge non-speech (neutral for $D_+$; original files for $D_0$, $D_-$). Top: dev EER (native: solid; alternative: dashed). Middle: mean $\Delta$PVI (bits/trial), bonafide (solid) and synthetic (dotted, A01--A06). Bottom: trials whose decision flips under the alternative delivery. Lines: mean over five seeds; bands: $\pm1$ s.d.\ (geometric for EER); dots: $\hat e$ per seed; labels: bonafide flips at $\hat e$. \detdef}
\label{fig:dev}
\end{figure}

Model selection is the last stage at which a shortcut could be caught before evaluation. Selection on the native dev delivery cannot distinguish the arms; only a dev set with an altered delivery exposes them. Under native dev delivery, every seed of the six detectors reaches a dev EER between 0.04 and about 1\,\% at its $\hat e$ (Figure~\ref{fig:dev}, top), meaning models trained on opposite rules ($D_+$ vs. $D_-$) pass with near-zero error. Because the native dev set preserves the training associations, validation rewards any learned rule, an instance of underspecification \citep{damour2022underspecification}.

Figure~\ref{fig:dev} also tracks the 25 epochs under an alternative delivery altering edge non-speech: neutral trimming for $D_+$, original files for $D_0$ and $D_-$. While the native dev EER falls to about 0.1\,\% for the fine-tuned and to about 1\,\% or below for the frozen detectors, the alternative delivery raises the error of the biased detectors at once (dashed lines). Because cross-entropy drives unperturbed bonafide scores to $\lambda \approx +10$, $\Delta$PVI is bimodal: trials either stay put ($|\Delta\mathrm{PVI}| < 0.1$ bits) or cross the boundary into large losses ($-4$ to $-10$ bits). The mean $\Delta$PVI ($-\Delta C_{\mathrm{llr}}$, middle) is therefore reported together with the share of decision flips (Figure~\ref{fig:dev}, bottom).

At $\hat e$, altering edge non-speech flips 53--96\,\% of the bonafide trials of $D_+$ across the five seeds and 36--76\,\% for $D^*_+$, while synthetic trials stay unaffected. The reversed arm mirrors this on original files, but not in every seed: three seeds of $D_-$ flip 97--99\,\% of bonafide trials ($-6.5$ to $-8.1$\,bits) and the other two flip 8 and 20\,\% ($-0.4$ and $-1.0$\,bits), so their mean of 65\,\% describes none of them; $D^*_-$ spreads between 40 and 99\,\% without such a gap. Selection does not merely miss this dependence, it can favour it: for $D_+$, $D^*_+$ and $D^*_-$, after the first epochs, as native dev EER falls, the mean proportion of flipped trials grows, so early stopping selects checkpoints among the most reliant on the shortcut.

The seeds do not all settle on the same rule. The neutral arm, which receives almost no boundary cue, gives the same answer in every seed (at most 0.1 and 3.5\,\% of bonafide trials flipped for $D_0$ and $D^*_0$). The arms that receive it disagree, and $D_-$ splits into two groups: counting a seed as having adopted the cue when it flips more than half of the dev bonafide trials at $\hat e$ under the alternative delivery, three of its five seeds adopt the inverted rule and two do not. The criterion is a convention defined on these flips; whether the adopted rule is used at evaluation is tested by the interventions of Section~\ref{sec:res-detector}. $D_-$ is also the least stable during training, across seeds and between the checkpoints of a single seed. The native dev EER differs only slightly between these outcomes: the three seeds of $D_-$ that adopt the inverted rule reach 0.12--0.16\,\% at $\hat e$, and the two that do not reach 0.08 and 0.11\,\%. Offering a shortcut therefore does not mean that the detector learns it: whether a run adopts the delivered cue, and how strongly, varies from seed to seed.

\begin{table}[pos=!htb]
\centering
\caption{Dev trials outside the easy region of data maps (\%) across epochs on ASVspoof~2019 LA, mean $\pm$ s.d.\ over five seeds, under each delivery: original, files as stored; neutral, edge silence trimmed in both classes; reversed, only in bonafide trials. Underlined: native dev delivery. Synthetic rows coincide for original and reversed, as both leave synthetic trials as stored. \detdef}
\label{tab:factors-dev}
\small
\begin{tabular}{ll cccccc}
\toprule
Delivery & Class & $D_{+}$ & $D_{+}^{*}$ & $D_{0}$ & $D_{0}^{*}$ & $D_{-}$ & $D_{-}^{*}$ \\
\midrule
original & bonafide   & \umsd{0.9}{0.5} & \umsd{9.2}{4.6} & \msd{1.8}{1.3}  & \msd{8.9}{12.6} & \msd{87.8}{25.8} & \msd{95.2}{5.5} \\
         & synthetic  & \umsd{4.7}{1.7} & \umsd{9.4}{8.5} & \msd{13.0}{5.0} & \msd{29.9}{7.9} & \msd{5.0}{3.6}   & \msd{7.5}{3.2}  \\
\midrule
neutral  & bonafide   & \msd{97.6}{3.3} & \msd{89.0}{7.9} & \umsd{1.0}{0.3} & \umsd{6.0}{3.3} & \msd{1.2}{0.9}   & \msd{3.6}{2.1}  \\
         & synthetic  & \msd{0.1}{0.1}  & \msd{2.0}{1.8}  & \umsd{4.0}{0.9} & \umsd{12.2}{11.3} & \msd{22.4}{7.7} & \msd{34.5}{7.9} \\
\midrule
reversed & bonafide   & \msd{83.1}{17.8}& \msd{86.4}{8.7} & \msd{1.2}{0.5}  & \msd{5.9}{3.9}  & \umsd{0.9}{0.4} & \umsd{7.3}{3.2} \\
         & synthetic  & \msd{4.7}{1.7}  & \msd{9.4}{8.5}  & \msd{13.0}{5.0}  & \msd{29.9}{7.9} & \umsd{5.0}{3.6} & \umsd{7.5}{3.2} \\
\bottomrule
\end{tabular}
\end{table}

Training dynamics point the same way without relying on the affine reader $\hat{q}$. Table~\ref{tab:factors-dev} maps each dev trial into dataset cartography coordinates~\citep{swayamdipta2020cartography} across epochs, reporting the percentage of trials outside the \emph{easy} region (high confidence, $p > 0.5$, and low variability, $\mathrm{std} < 0.2$), as mean and standard deviation over seeds. Under their native delivery, almost every bonafide trial stays in the easy region. Under the neutral delivery, however, 97.6\,\% of bonafide trials for $D_+$ are ejected from the easy region, showing that their apparent training ease was anchored to boundary silence. The reversed detectors mirror this behavior: their bonafide trials leave the easy region when original files restore leading silence, while synthetic trials leave it when neutral delivery strips it away. The spread over seeds is again largest for $D_-$ on original files. The fine-tuned neutral detector $D_0$ keeps its bonafide trials in place under every delivery, although more of its synthetic trials leave the easy region on original files than on its own delivery, while its frozen counterpart $D^*_0$ moves more.

The answer to the selection test is the same for every seed and every arm: model selection on native delivery is blind to shortcut learning, including whether a given seed has adopted the cue. Observing validation loss under a single delivery identifies which trials are difficult, but only an active intervention on delivery shows whether high confidence rests on the delivered cue.

\subsection{Direction at evaluation}\label{sec:res-eval}

\begin{figure}[pos=!h]
\centering
\includegraphics[width=0.8\textwidth]{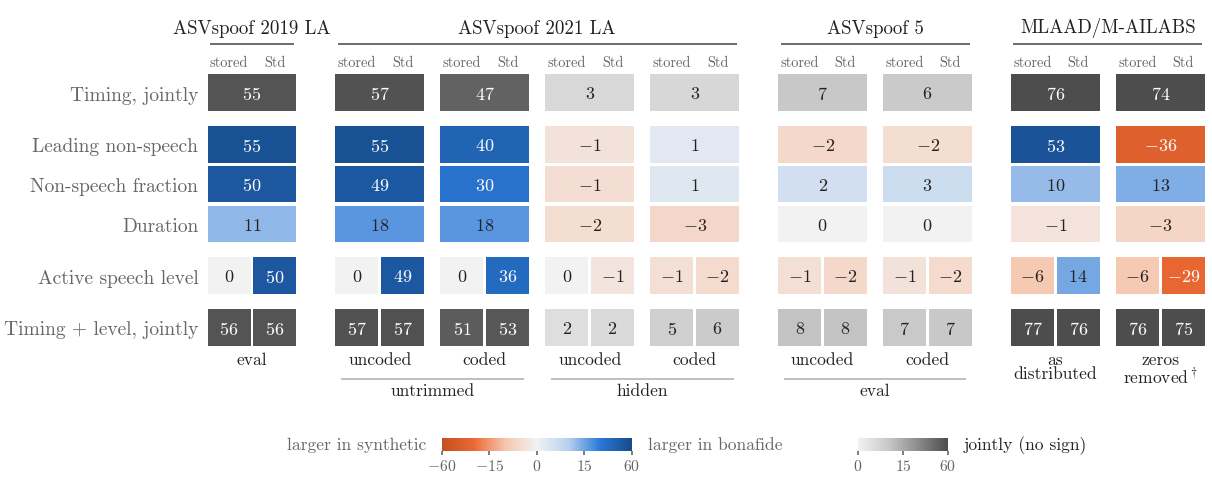}
\caption{Usable information offered by evaluation sets (\% of $H(Y)=1$\,bit) for stored files and standardised inputs (Std, as delivered to frozen detectors).}
\label{fig:eval-offer}
\end{figure}

If a detector internalizes the cue association delivered during training, its error on another set should depend on whether that set keeps, erases or reverses that association. Figure~\ref{fig:eval-offer} shows what each evaluation set offers. ASVspoof~2019 LA and untrimmed 2021 LA keep the direction of the training files, with leading non-speech larger in bonafide trials. The hidden subset of 2021 LA erases timing, and ASVspoof~5 nearly erases it, with leading non-speech slightly larger in synthetic trials. MLAAD keeps the direction through an artefact of its own: leading non-speech, which on bonafide files is the zero padding, carries most of the class information, and reverses once the zeros are stripped. Under standardisation, the active speech level carries much of the class information in 2019 LA but adds almost nothing to timing: it is a copy of the non-speech cue, not an independent one.

On average over seeds, the benchmark results follow this expectation (Table~\ref{tab:results}): what changes between sets is the order of the arms, not only the level of error. Where the direction is kept, on 2019 LA, untrimmed 2021 LA and MLAAD as distributed, error grows from the original to the neutral to the reversed arm in both regimes ($D_+ < D_0 < D_-$), although the reversed detectors spread widely across seeds. Where it is erased or slightly reversed, on the hidden subset and ASVspoof~5, the original detectors become the worst of their regime and the neutral and reversed ones the best, with no order between these two that exceeds the spread over seeds.

\begin{table}[pos=h]
\centering
\caption{EER (\%) on $\lambda$ at $\hat e$, mean$_{\pm\text{s.d.}}$ over five seeds (bold: best per column); in parentheses, FRR\,/\,FAR (\%) at $\lambda=0$, mean over seeds. ASV19, ASV21, ASV21H: ASVspoof~2019 LA, 2021 LA untrimmed and hidden subset; ASV5: ASVspoof~5; MLAAD: MLAAD/M-AILABS; $u$/$c$: uncoded/coded. \detdef}
\label{tab:results}
\footnotesize
\setlength{\tabcolsep}{2pt}
\begin{tabular}{@{}l c @{\hspace{6pt}} cc @{\hspace{7pt}} cc @{\hspace{7pt}} cc @{\hspace{7pt}} c@{}}
\toprule
Det. & ASV19 & ASV21$_u$ & ASV21$_c$ & ASV21H$_u$ & ASV21H$_c$ & ASV5$_u$ & ASV5$_c$ & MLAAD \\
\midrule
$D_{+}$     & \bvcell{0.2}{0.0}{0.1/0.3} & \bvcell{0.3}{0.1}{0.3/0.3} & \vcell{5.0}{1.7}{10/0.2} & \vcell{18}{4.5}{97/0.1}  & \vcell{26}{4.3}{99/0.1}  & \vcell{7.1}{3.3}{64/0.6}  & \vcell{21}{3.9}{85/0.1}  & \bvcell{23}{2.8}{28/24} \\
$D_{+}^{*}$ & \vcell{1.2}{0.6}{2.1/0.8}  & \vcell{1.2}{0.5}{2.8/0.5}  & \bvcell{2.4}{0.4}{12/0.3}  & \vcell{45}{20}{96/0.1}   & \vcell{52}{23}{98/0.0}   & \vcell{12}{6.7}{38/2.1}   & \vcell{30}{12}{66/1.0}   & \vcell{28}{3.5}{28/31}  \\
\midrule
$D_{0}$     & \vcell{4.6}{1.9}{0.5/12}   & \vcell{5.2}{1.9}{2.2/11}   & \vcell{9.8}{2.7}{17/6.8}   & \bvcell{9.8}{1.7}{29/5.0}& \bvcell{13}{0.8}{59/2.2} & \bvcell{2.8}{1.1}{1.1/6.8}& \vcell{14}{1.2}{30/2.7}  & \vcell{30}{1.8}{4.7/66} \\
$D_{0}^{*}$ & \vcell{6.0}{1.8}{7.8/10}   & \vcell{6.2}{1.6}{8.1/11}   & \vcell{12}{3.7}{26/6.8}    & \vcell{10}{2.1}{34/5.8}  & \vcell{15}{2.2}{52/4.6}  & \vcell{4.7}{1.5}{13/5.4}  & \vcell{16}{3.9}{42/3.0}  & \vcell{35}{5.3}{23/50}  \\
\midrule
$D_{-}$     & \vcell{30}{16}{67/16}      & \vcell{31}{16}{68/15}      & \vcell{37}{17}{79/13}      & \vcell{11}{1.8}{14/9.8}  & \vcell{15}{2.3}{35/6.2}  & \vcell{3.8}{2.0}{8.8/5.1} & \vcell{14}{2.4}{40/2.4}  & \vcell{51}{15}{87/36}   \\
$D_{-}^{*}$ & \vcell{43}{12}{87/13}      & \vcell{45}{12}{88/12}      & \vcell{59}{12}{95/8.1}     & \vcell{11}{2.3}{20/7.7}  & \vcell{17}{4.4}{39/5.1}  & \vcell{3.6}{0.8}{2.2/5.8} & \bvcell{12}{1.4}{24/3.1} & \vcell{52}{9.1}{62/47}  \\
\bottomrule
\end{tabular}
\end{table}

The errors at the uncalibrated threshold $\lambda=0$ show how each arm fails. On 2019 LA, the original detectors make almost no errors, the neutral ones err by accepting synthetic trials and the reversed ones by rejecting bonafide trials, the class whose dev trials had already left the easy region under the original delivery (Table~\ref{tab:factors-dev}). Uncoded 2021 LA, which shares mechanisms and speakers with 2019 LA, repeats this pattern, and coding shifts every detector the same way, towards rejecting more bonafide and fewer synthetic trials, without changing the ranking within each regime.

The hidden subset removes the bonafide non-speech on which the original detectors relied: they reject almost every bonafide trial (96--99\,\%) while still rejecting the synthetic ones, and the frozen one loses even its ranking. The neutral detectors degrade moderately, whereas the reversed ones improve over untrimmed 2021 LA, since their bonafide trials now lack leading non-speech, as in training. Uncoded ASVspoof~5, whose files are partly trimmed, behaves like the hidden subset: the original detector still ranks the trials well but rejects most bonafide ones at $\lambda=0$ (FRR 64\,\% with an EER of 7.1\,\%), and the neutral and reversed detectors reach the lowest errors. Its coded trials show the same shift as coding in 2021 LA.

MLAAD adds new sources of variation, 150 synthesis systems and 51 languages, and raises the error of every detector. As distributed, the padding keeps the training direction, and the original arm has the lowest mean error in both regimes, clearly for the fine-tuned detectors and within the spread over seeds for the frozen ones. 

On average over seeds, each arm thus succeeds where the evaluation set offers the association it received and fails where it does not: the detector that is worst on 2019 LA, $D^*_-$, is among the best on coded ASVspoof~5. In this setting, the ranking of the arms across benchmarks reverses with whether a set keeps the delivered association, so it does not by itself measure the detection of the synthesis trace.

\subsection{Does the detector use the cue?}\label{sec:res-detector}

While Section~\ref{sec:res-eval} showed that, on average over seeds, benchmark performance mirrors whether an evaluation set preserves the training association, observing unmodified files cannot establish functional reliance: because the leading non-speech of an unaltered trial is determined by its generative system ($M \to C_d$), the shortcut cue and the synthesis trace co-vary by construction. A stronger test requires intervening directly on the observable waveform, perturbing the target cue while holding the generative mechanism ($M$) and spoken content ($U$) invariant, at least approximately.

\begin{figure}[pos=!htb]
\centering
\includegraphics[width=\textwidth]{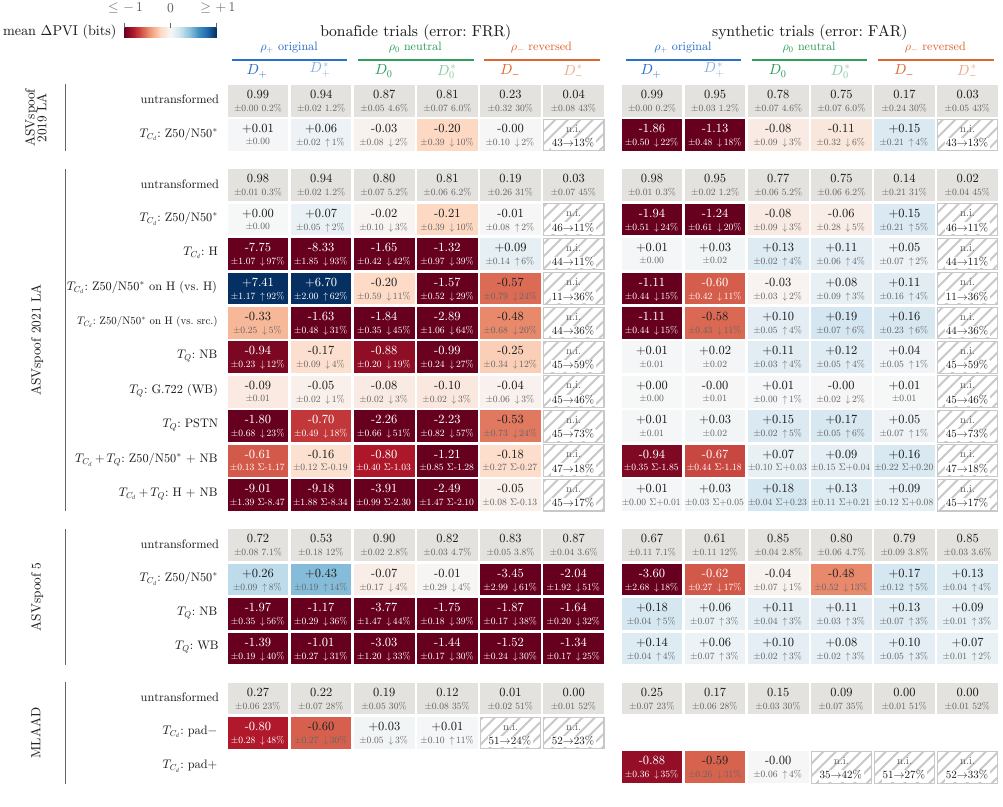}
\caption{Paired interventions (Section~\ref{sec:recipe}), each trial against its untransformed source; mean $\pm$ s.d.\ over five seeds. Cells: mean $\Delta$PVI (bits/trial) and trials crossing the reader's boundary ($\downarrow$: $\mathrm{PVI}_0>0 \to \mathrm{PVI}_1<0$; $\uparrow$: the reverse). Grey: mean $\mathrm{PVI}_0$ (max 1\,bit) and error at the EER threshold $\tau$ (FRR bonafide, FAR synthetic). Hatched (n.i.): mean $\mathrm{PVI}_0<0.1$\,bit, pooled EER before $\rightarrow$ after. $\Sigma$: sum of the single shifts on the class log-odds scale (Section~\ref{sec:recipe}). Seeds with a flat reader ($\alpha=0$) count as zero. \detdef}
\label{fig:eval-nodes}
\end{figure}

As set out in Section~\ref{sec:fw-pvi}, a protocol intervention ($T_{C_d}$) that acts through the delivered cue should move $D_+$ and $D_-$ in opposite directions, as far as each seed adopted its rule, and leave $D_0$ in place. A channel intervention ($T_Q$), which is not designed to move the cue, should instead shift every arm, $D_0$ included, in the same direction, though not necessarily by the same amount. Figure~\ref{fig:eval-nodes} puts both predictions to the test on every benchmark. Each cell reads the same pairs twice: the mean $\Delta$PVI gives how far the evidence moves, and the arrow how many decisions cross the reader's boundary ($\mathrm{PVI}=0$). The two need not agree, since a mean over trials can mix many trials that barely move with a few that lose several bits. The grey row uses another boundary, the EER threshold $\tau$ of each seed, and gives the error before any intervention. Where that baseline carries almost no class information, $\Delta$PVI is ill-conditioned, and the hatched cells (n.i.) give the pooled EER instead.

\begin{figure}[pos=!htb]
\centering
\includegraphics[width=\textwidth]{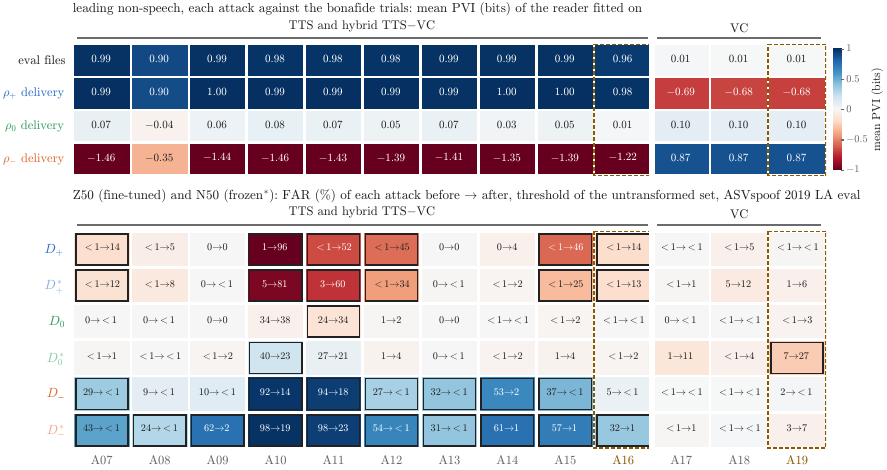}
\caption{Z50 (fine-tuned) and N50 (frozen$^*$) per attack of ASVspoof~2019 LA eval; dashed: A16 and A19, same systems as training attacks A04 and A06. Top: mean PVI (bits) of leading non-speech alone against the bonafide trials, for a reader fitted on the evaluation files or on each arm's training delivery; negative: points to the bonafide class. Bottom: FAR (\%) before $\rightarrow$ after at the EER threshold of the untransformed set, mean over five seeds; boxed: change of 10 points or more. \detdef}
\label{fig:eval-attack}
\end{figure}

On ASVspoof~2019 and 2021 LA, bonafide files keep their natural leading non-speech while most synthetic files lack it, so Z50 acts on synthetic trials, and the three arms respond as predicted. $D_+$ loses almost two bits per synthetic trial on 2019 LA, concentrated in about one trial in five, which loses more than five bits while most barely move; N50 moves $D^*_+$ the same way. $D_0$ and $D^*_0$ stay close to zero on these trials. The reversed detectors move the other way. On 2019 and 2021 LA, the scores of the three seeds of $D_-$ that adopt the inverted rule point to the wrong class, which is itself a sign of the shortcut: a domain shift can remove the information of a score that is almost error-free on dev, but rarely reverses it. These seeds carry no usable information and add zero to the cells of $D_-$, so its gain under Z50 comes from the two seeds that do not adopt the rule, while the response of the three shows in error rates (Figure~\ref{fig:eval-attack}). $D^*_-$, uninformative on unaltered files, lowers its pooled EER from 43 to 13\,\% once N50 gives every file a leading segment. The untrimmed files of 2021 LA repeat this pattern.

Figure~\ref{fig:eval-attack} splits the first row of Figure~\ref{fig:eval-nodes} (synthetic trials of 2019 LA) by attack, and adds the class information that leading non-speech alone carries for each attack. For text-to-speech and hybrid systems (A07--A16), leading non-speech alone separates synthetic from bonafide trials, and the original delivery makes it a bonafide cue: Z50 misleads $D_+$, raising its FAR on A10 from 1 to 96\,\% without modifying the speech, and N50 does the same for $D^*_+$. The reversed detectors, which on average learned leading non-speech as synthetic, respond in the opposite direction: their FAR falls on every one of these attacks.

The response is uneven across these attacks. Z50 leaves A09 and A13 untouched for $D_+$ but overturns A10 and A11, the two attacks that $D_0$ separates worst before the intervention, so on these two the cue dominates the decision. A12 and A15 show a second pattern: $D_0$ errs on at most 1\,\% of them, so something other than leading non-speech separates them, yet Z50 raises the FAR of $D_+$ by about 40 points while that of $D_-$ falls, the full pattern that Section~\ref{sec:fw-pvi} predicts: the original detector relied on the shortcut although other evidence was within reach.

Voice conversion systems (A17--A19), in contrast, inherit the boundary timing of their source recordings: leading non-speech carries negligible class information, and the original delivery rule even misleads. $D_+$ nonetheless rejects these attacks before any intervention, so on voice conversion its decision does not follow the cue; Z50 barely changes this, though it is a weak test on files that already carry natural non-speech. Finally, the neutral detectors are not always unaffected: $D_0$ moves on A11, and $D^*_0$ responds to N50 on A10, A17 and A19, where the other detectors barely move on A19. N50 thus also reaches the frozen detectors through a route other than the delivered cue, not identified here.

On the hidden subset of 2021 LA, three rows form a chain over the same recordings: H compares each trimmed file with its untrimmed source, and Z50 on H compares the restored file with the trimmed one (vs.\ H) and with the untrimmed source (vs.\ src.), so the last is, up to rounding, the sum of the first two. A detector that relies only on leading non-speech should lose under H, recover under restoration, and end near zero against the source. $D_+$ follows this chain: H turns 97\,\% of its bonafide trials to the synthetic side, prepended zeros turn 92\,\% back, and the restored files end within a third of a bit of their sources, so the fine-tuned detector treats digital zeros much like the natural non-speech that trimming removed. $D^*_+$ loses as much but recovers only part with noise, which on these trimmed files also costs $D^*_0$. The reversed detectors follow their rule: $D_-$ does not lose under H and loses when zeros are restored, and the EER of $D^*_-$ falls under H and rises again when noise is prepended. H also acts through a route not identified here (it also removes trailing non-speech and trims with its own margins), which may explain part of the response of $D_+$: $D_0$, which Z50 barely moves, loses 42\,\% of its bonafide decisions under H and does not recover them. On synthetic trials, H barely moves any detector, and restoration acts as Z50 does on untrimmed files.

On the channel rows of 2021 LA, NB (the 8\,kHz codecs) and PSTN (a telephone line) shift every detector toward the synthetic class: bonafide trials lose usable information under every arm, synthetic trials gain slightly, and the EER of $D^*_-$ rises, more under PSTN. The 16\,kHz codec G.722 barely moves any detector. Unlike the protocol interventions, the channel never moves $D_+$ and $D_-$ in opposite directions, and the neutral detectors are among the most affected (under PSTN, $D_0$ and $D^*_0$ lose more than $D_+$): the shift does not run through the delivered cue.

The joint rows keep the sign of the sum of single shifts ($\Sigma$), though not always its size.

A recalibration would recover part of the loss under H: refitting $\hat{q}$ on the trimmed scores of $D_+$ (Eq.~\eqref{eq:info-calib}) recovers most of the lost information (84\,\% on average over seeds), yet restores only about 40\,\% of the usable information before trimming. Most of the loss is thus a shift of the scores across the threshold, but the trimmed scores also separate the classes less well (Table~\ref{tab:results}). Since the refit uses labelled transformed trials, these values bound what recalibration can recover, not what a deployed detector would.

ASVspoof~5 repeats these tests on a corpus whose bonafide files are partly trimmed, so Z50 changes leading non-speech in both classes and the opposite responses appear in both columns: on bonafide trials, $D_+$ and $D^*_+$ gain while $D_-$ and $D^*_-$ lose, and on synthetic trials $D_+$ loses while the reversed detectors gain slightly; $D_0$ barely moves. $D^*_0$, however, responds to N50 on synthetic trials almost as much as $D^*_+$, so that cell of $D^*_+$ is not read as reliance. The loss of $D_-$ on bonafide trials splits by seed: the three seeds that adopt the inverted rule on dev (Section~\ref{sec:res-dev}) lose several bits per trial, the other two almost nothing. The codecs of ASVspoof~5, split only into NB and WB, again shift every detector toward the synthetic class, WB almost as much as NB because some 16\,kHz conditions use low bit rates; $D_0$ again loses most, with a large spread over seeds.

On MLAAD, whose bonafide padding keeps the training direction (Section~\ref{sec:res-eval}), every detector extracts little usable information before any intervention. Since $\text{pad}-$ acts on bonafide and $\text{pad}+$ on synthetic trials, a detector that reads boundary non-speech as bonafide should lose under both, a reversed one should gain, and a neutral one should stay in place. The original detectors lose on both sides, turning 30--48\,\% of the affected trials, and the EER of the reversed detectors falls under both interventions in both regimes. $D_0$ does not move, while the EER of $D^*_0$ rises under $\text{pad}+$, possibly because inserted zeros also change the level of the speech under standardisation (Section~\ref{sec:recipe}).

\section{Discussion and limitations}\label{sec:discussion}
\begin{figure}[pos=!htb]
\centering
\includegraphics[width=\textwidth]{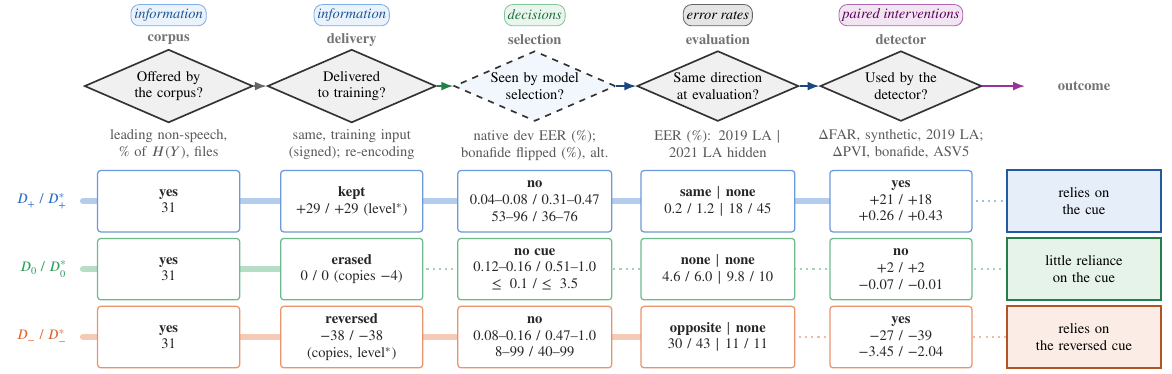}
\caption{The chain of Figure~\ref{fig:flow} measured for the six detectors; fine-tuned / frozen, mean or range over five seeds. Top: kind of evidence. Bold: answer to the test; grey labels: the other lines; 2021 LA hidden: uncoded trials. Flipped: dev bonafide trials whose decision flips at $\hat e$ under the alternative delivery; $\Delta$FAR: Z50/N50 on synthetic trials, mean over attacks (Figure~\ref{fig:eval-attack}); $\Delta$PVI: Z50/N50 on bonafide trials (Figure~\ref{fig:eval-nodes}). Solid track: the cue passes the test, dotted otherwise.}
\label{fig:chain-measured}
\end{figure}

\paragraph{The chain for each detector.}\label{sec:res-summary}
Figure~\ref{fig:chain-measured} brings the results of every arm together along the diagnostic chain. Each test is answered with the evidence that fits it: usable information for what the files offer and the recipe delivers, decisions for what model selection sees, error rates for the direction at evaluation, and paired interventions for whether the detector uses the cue. Usable information is what places the cue in the files, in the delivered inputs and in the scores on one scale. In $D_+$, the boundary shortcut is offered by the corpus, delivered intact by the training recipe, hidden from standard model selection, and used at evaluation in every seed, to a degree that varies across seeds. In $D_-$, delivery inverts the cue's sign; three of the five fine-tuned seeds adopt the inverted rule almost completely on dev and two only partly, and on average the detector fails whenever evaluation sets retain natural protocol silence. Only in $D_0$ is the cue neutralized at delivery, and all seeds show little reliance on it, although it responds to the hidden subset through a route other than the cue. In the frozen regime the test is weaker: N50 prepends noise at speech level rather than the non-speech that was delivered, and $D^*_0$ also responds to it on some sets, so the frozen detectors are read as relying on the cue only where $D^*_0$ stays in place. The files stored on disk do not set the decision rule: the delivery fixes which association is offered and the direction of the rule if it is adopted, while whether a given run adopts it varies with the seed.

\vspace{-6pt}
\paragraph{Entangled factors.}
The framework treats a recording as the product of separate components ($Z$, $R_U$, $C_d$, $C_i$) and an intervention as a change of one of them. In real signals these factors are correlated, and a change of the waveform moves more than its target: removing boundary non-speech also shortens the file, and inserting a segment also changes its length and level. The delivery entangles them further: as the re-encoding column of Figure~\ref{fig:chain-measured} shows, trimming the edges in the neutral arm still delivers duration as copies, and standardisation adds a copy of the cue as level, so removing a cue at one stage does not remove it from the input. Each corpus adds further nuisances, such as codecs, languages, speakers and synthesis systems, that vary together with the class and are hard to model one by one. The neutral arm separates part of these effects but not all of them, so the interventions locate reliance on what the arms change jointly rather than on leading non-speech in isolation. Leading non-speech is also the only cue intervened on here; the level cues that standardisation creates are measured, and intervening on them, or on other architectures and training corpora, would show how far the same mechanism reaches.

\vspace{-6pt}
\paragraph{Instability across seeds.}
When the delivery leaves a shortcut available, the runs studied here are less reproducible: the neutral arm gives the same answer in every seed, whereas the arms that offer the cue spread, and $D_-$ splits into seeds that adopt the inverted rule and seeds that do not, with almost the same native dev EER (Section~\ref{sec:res-dev}). A cue that separates the training classes as well as the trace adds solutions to the training problem: a run can settle on one that relies on the cue, on the trace or on a mixture of both, and what differs between seeds (the initialisation, the batch order and the delivery draws) appears to decide which. The availability of a shortcut therefore does not force the detector to use it, but it turns a single training run into one draw from a set of rules that model selection on the native delivery cannot tell apart. The frozen detectors spread as well, so fine-tuning the front-end is not required. Five seeds, and an adoption criterion that is a convention, show this spread clearly but neither explain it nor estimate how often a run adopts the cue.

\vspace{-6pt}
\paragraph{Estimator constraints.}
Usable information depends on the family of readers. Additive readers on the descriptors avoid overfitting but miss information carried only by combinations of cues. On the scores, the logarithmic loss has no lower bound, so a few confident errors can dominate a mean $\Delta$PVI, which is why the share of trials that cross the boundary is reported with it. $\Delta$PVI is also read through the reader fitted on the untransformed scores: its size scales with the slope, and because the reader keeps the direction of the score, a detector whose scores point to the wrong class carries no usable information however strongly it responds, as do the seeds of $D_-$ that adopt the inverted rule on 2019 and 2021 LA. Detectors are therefore compared through $\Delta$PVI, the share of flipped trials and the error rates together; when a detector carries almost no information, $\Delta$PVI is ill-conditioned and error rates replace bits.

\vspace{-6pt}
\paragraph{Beyond speech.}
The same chain can be followed in any recipe that transforms stored data before training: cropping and resizing in vision, truncation and tokenisation in text, resampling and windowing in physiological signals. Each of these steps can preserve, erase, reverse or re-encode an association that the stored data contain. The three checks used here, measuring what the recipe delivers, selecting models under an alternative development delivery and testing reliance with paired interventions against a neutral control, require only candidate descriptors of the cue and a way to intervene on it, so they would carry over to these settings; whether they expose shortcuts there as they do here remains to be tested.

\section{Conclusion}\label{sec:conclusion}
Speech deepfake detectors do not learn from the recordings stored on disk but from what the training recipe delivers. On ASVspoof~2019 LA, the recipe of a self-supervised detector delivers the leading non-speech of the files with its direction, while the training window and input standardisation re-encode it as copy counts and active speech level. Retraining the detector under three delivery arms showed that the delivered association sets the direction of the rule a detector learns when it adopts the cue, and that whether a run adopts it varies from seed to seed. A development set that shares the training delivery distinguishes neither oppositely biased detectors nor seeds that adopted the cue from seeds that did not; an altered development delivery does.

Within the detectors studied, cross-benchmark rankings follow whether an evaluation set keeps, removes or reverses the delivered association. Paired waveform interventions test the reliance directly: prepending digital zeros leads detectors trained with the cue to accept synthetic trials without modifying the speech, removing boundary non-speech leads them to reject bonafide trials, and restoring it recovers them for the fine-tuned detector; the reversed detectors move the other way and the neutral ones barely move, with exceptions that point to routes other than the cue. Under silence removal, a labelled refit recovers most of the information lost under the fixed reader, yet restores less than half of what the scores carried before trimming: the loss is mostly a shift of the scores across the threshold, but the trimmed scores also separate the classes less well.

Usable information made these steps comparable. Error rates on altered files, attributions on the input or class distributions of the stored files each look at one point of the chain in their own units; usable information measures the stored files, the delivered inputs and the detector scores in one unit, so it follows one cue from the corpus to the decision. On the scores it measures how far the evidence moves rather than counting threshold crossings, and its pointwise form shows which trials an intervention moves and how much of the loss a recalibration could recover, using only the scores of the detector.

These results concern one family of detectors, one training corpus and one intervened cue. Within that scope, they suggest auditing what a recipe delivers, testing model selection under an alternative development delivery, and testing reliance with paired interventions alongside a neutral control before cross-corpus results are read as evidence of a learned synthesis trace. The method itself is not tied to that scope: wherever a training recipe stands between stored data and a model, the same checks could help tell whether the model learned the task or the delivery.

\section*{Acknowledgements}

This work has received funding from MCIN/AEI/10.13039/501100011033 under Grant PID2024-155948OB-C53.

\section*{Declaration of generative AI and AI-assisted technologies in the manuscript preparation process}

During the preparation of this work, the authors used Claude (Anthropic) and Gemini (Google) to assist with the writing and editing of the manuscript and to help check the consistency of the reported results with the experimental outputs. The experimental design, implementation and analysis were carried out by the authors. After using these tools, the authors reviewed and edited the content as needed and take full responsibility for the content of the publication.

\bibliographystyle{cas-model2-names}
\bibliography{references}

\end{document}